\documentclass[11pt]{article}

\usepackage[letterpaper,top=0.9in,bottom=1.0in,left=1.05in,right=1.05in]{geometry}

\usepackage{newtxtext,newtxmath}
\usepackage{microtype}
\usepackage{setspace}
\usepackage{graphicx}
\usepackage{amsmath}
\usepackage{natbib}
\usepackage{authblk}
\usepackage{booktabs}
\usepackage{caption}
\usepackage[hidelinks]{hyperref}

\title{The Value of a Quantum Calculation: Precision, Sample Complexity, and Uncertainty Reduction in Scientific Inference\\
\large LA-UR-26-30657}

\author{Giri Gopalan\thanks{\texttt{ggopalan@lanl.gov}}}
\author{Amy E. Lovell}
\author{Anna Hayes}
\author{Ionel Stetcu}
\author{Sven Rudin}
\author{Stephan Eidenbenz}

\affil{Los Alamos National Laboratory, Los Alamos, New Mexico, 87545, United States}

\date{November 2026}

\begin{document}

\maketitle

\begin{abstract}
We investigate how a small number of quantum-computed data points can reduce uncertainty in important physical quantities, and how the statistical precision of quantum calculations affects uncertainty reduction. Using Bayesian inference with simulated quantum-computed data, we demonstrate significant and quantifiable uncertainty reduction with as few as 1--10 quantum calculations in two physically motivated applications: inference of the cold curve of anhydrous phase B, a high-pressure magnesium silicate mineral, and inference of the $^{239}\mathrm{Pu}(n,2n)$ nuclear reaction cross section. In both cases, we find that a small number of sufficiently precise calculations can sharpen inference of physical quantities, including reductions in posterior standard deviation exceeding 50\%. We also examine how computational precision relates to the total quantum resources needed to achieve specific inference objectives. Under a resource-scaling approximation, these tradeoffs suggest problem-dependent precision targets that may be more resource efficient than maximizing precision of an individual calculation. Overall, our results illustrate how statistical methodology, particularly Bayesian inference, can help characterize the scientific impact of quantum computing.
\end{abstract}

\section{Introduction}
Fault-tolerant quantum computers are expected to be developed within the next several years with resources (e.g., qubits, T-gates, circuit depth) sufficient to perform calculations that are too complex to be performed on classical computers. Thus, promising and impactful applications of quantum computing (QC) in quantum chemistry and nuclear physics are within reach. For example, in quantum chemistry ground state energy estimation can be performed using quantum algorithms involving quantum phase estimation (QPE), Hamiltonian simulation, and Trotterization, with rigorous precision guarantees available under suitable assumptions \citep{lin2022heisenberg}. In nuclear physics, cross sections could be extracted by combining standard quantum algorithms like state preparation, Trotter evolution, and Hadamard tests \citep{kwgf-jdbn}.

Whereas classical computational studies are often characterized by their time and memory requirements, fault-tolerant quantum algorithms are more naturally assessed in terms of resources such as logical-qubit count, circuit depth, and non-Clifford-gate cost. A complementary and comparatively unexplored question is statistical: how many quantum-computed data points are required for reliable downstream scientific inference? This question is important because each such data point may require a costly end-to-end computation, including state preparation, time evolution, and measurement. For instance, logical operations requiring classical feed-forward may occur on timescales of order \(10\,\mu\mathrm{s}\) or longer \citep{gidney2021factor}, and superconducting architectures assume surface-code cycle times on the order of \(1\,\mu\mathrm{s}\), which implies an effective sequential logical-layer rate of \(10^4\)--\(10^6\) Hz as an order-of-magnitude estimate. A circuit with logical depth \(10^{12}\) would require \(10^7\) s, which is $\approx 100$ days. Here, a single quantum computation denotes the complete simulation required to produce one data point for downstream analysis; for example, the ground-state energy of a specified Hamiltonian.

The ensuing line of research bears some resemblance to quantum estimation theory where there are known bounds on the variance of an estimator as a function of sample size. For example, the work of \citet{PhysRevLett.125.120505} shows how a sequential Bayesian experimental design can be used to reduce uncertainty in a physical parameter -- phase of light -- close to fundamental limits for some values of the parameter space. Bayesian sequential design is also used in the context of Hamiltonian learning in \citet{granade2012robust}. In the current work, instead of data being generated in a traditional experiment, these data are hypothetically generated from a quantum computer though a similar type of analysis can be applied in determining uncertainty reduction. Moreover, we prefer to characterize uncertainty with an entire probability distribution instead of solely presenting estimator variance.

We will consider two demonstration applications, both with tangible implications for real scientific problems -- the first is with regards to inferring cold curve parameters from ground state calculations done on a quantum computer, and the second is reducing uncertainty in cross section estimates over energy ranges that are difficult to measure with traditional experiment as evidenced by large variability in experimental data. In both cases, we will show how a small set of quantum computations (i.e., 1--10) can substantially reduce uncertainties, and we will quantify this reduction. We emphasize that this work is a prospective study; we investigate the downstream scientific impact of hypothetical high-accuracy quantum computations instead of executing quantum algorithms on existing hardware. As such, this approach allows us to quantify the number of data points needed for a specific precision without assuming a particular hardware implementation. All conclusions are therefore conditional on assumed precisions of quantum-computed data, though we examine several orders-of-magnitude for precision levels.

\section{Methodology: Uncertainty quantification via Bayesian inference}
Our main tool for uncertainty quantification is the use of Bayesian statistics in order to infer a (posterior) probability distribution over the physical quantity of interest and to highlight how this distribution is constrained with data points generated by an accurate quantum computer. We use a normal distribution but test the sensitivity of this assumption using a $t$ distribution with 3 degrees of freedom ($t_3$) as a means of examining robustness to model specification and to allow for heavy-tailed errors. In both application demonstrations, the mean of the data distribution is assumed to follow a physically-motivated nonlinear expression, and the variance encodes error from the quantum computer. This error may be due to a variety of sources, such as approximation of a Hamiltonian and finite precision (i.e., discretization error). Our objective in this work is not to apportion or attribute errors in quantum calculations to these different sources, but rather to account for all such errors when simulating quantum-computed data at different orders of magnitude of precision. In both applications, we choose prior distributions derived from subject matter expertise.

Because we are interested in assessing the implications of only a few quantum calculations, we are restricted to small samples and asymptotic arguments need not apply. A reasonable option in such a small-sample regime is Bayesian inference, though a usual difficulty in its implementation is computation with analytically difficult posteriors. In order to conduct Bayesian computation for the examples that follow, we make use of well-established options: slice within Gibbs sampling \citep{neal2003slice} and importance sampling \citep{robert2004montecarlo}. We next proceed to go through two key scientific demonstrations.

\section{Scientific examples}
Our statistical demonstration of uncertainty reduction via quantum computing is centered on the inference of two physical objects: the first is the cold curve of anhydrous phase B, and the second is a $^{239}$Pu(n,2n) cross section. More details are given for both of these examples in the following subsections.

\subsection{Anhydrous phase B cold curve}
Anhydrous phase B, \(\mathrm{Mg}_{14}\mathrm{Si}_5\mathrm{O}_{24}\), is a magnesium silicate mineral that is stable at high pressures in the Earth's upper mantle and is potentially important for understanding the X-discontinuity that has been observed in subcontinental and subduction zone environments \citep{anhyd}; the X-discontinuity is a seismic boundary where seismic velocities change abruptly and may indicate a mineral phase transition. For the present work, this mineral serves as an example of resolving equation of state via quantum computing because \citet{song2023anhydrous} reported cold-curve parameters that differ in equilibrium volume and bulk modulus using two different density functional theory (DFT) approaches, local density approximation (LDA) and generalized gradient approximation (GGA). LDA and GGA approximate the exchange-correlation functional in different ways (the former involves local electron density whereas the latter also uses its gradient), leading to different cold curves. Moreover, the size of this periodic magnesium silicate makes it difficult to compute ground state with classical methods. The cold curve of anhydrous phase B provides the non-thermal contribution to its equation of state, which is important for predicting its response to compression at high pressures.

Despite the fact that we are using anhydrous phase B as a test material for quantum calculations of ground state energy, it is worth discussing the FeMo cofactor (FeMoco) of nitrogenase because it has become a benchmark for fault-tolerant quantum computing in quantum chemistry. \cite{reiher2017elucidating} introduced FeMoco as an application of fault-tolerant quantum chemistry that combines classical electronic-structure approaches with high-accuracy quantum calculations for specific transition structures. Subsequent work in \citet{lee2021efficient} has reduced resource estimates required for FeMoco electronic-structure calculations for a single Hamiltonian, but in practice resolving the full catalytic mechanism may require tens to hundreds of high-accuracy quantum electronic-energy calculations. While our uncertainty reduction framework could be applied to the more complex FeMoco use case, we use anhydrous phase B as our main inference task as it allows for a cleaner illustration of how very few high accuracy data points enable scientific inference. Anhydrous phase B provides a larger periodic crystallographic cell compared with FeMoco, though FeMoco is a benchmark with substantial electronic correlation structure; exact quantum resources will depend not only on atom count but also on the basis and active-space chosen \citep{Rubin2023}. To be precise: we show how data points of the anhydrous phase B cold curve can help determine which approach (LDA or GGA) is most realistic, and how to directly infer the cold curve using such quantum computed data.

\begin{figure}[htbp]
    \centering
    \includegraphics[width=.75\textwidth]{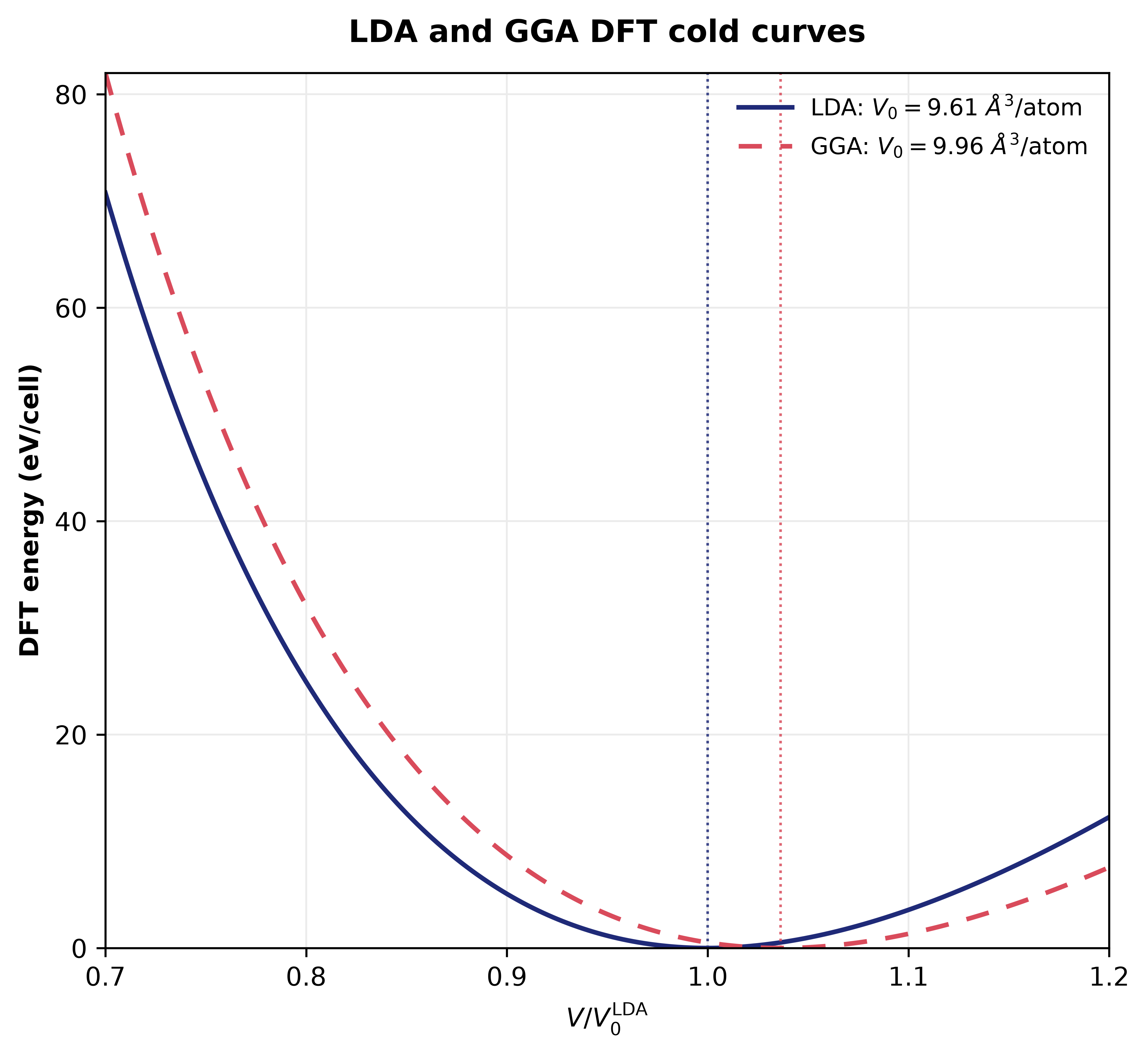}
    \caption{An illustration of LDA and GGA DFT cold curves for anhydrous phase B; parameters are as in Table~\ref{tab:anhB_coldcurve} and reported in \cite{song2023anhydrous}.}
    \label{fig:cold_curves}
\end{figure}

Throughout this analysis, we appeal to the third-order Birch-Murnaghan (BM, or BM3) parameterization of the cold curve, which gives the ground state energy for different volumes/bond-lengths of the material being studied \citep{Birch1947,Murnaghan1944}. The Birch--Murnaghan equation of state is a standard representation of cold curves derived from physical considerations. Cold curve parameters for the two aforementioned DFT approaches are shown below, as well as an illustration of the cold curves in Figure~\ref{fig:cold_curves}.

\begin{table}[htbp]
    \centering
    \caption{Shown are LDA and GGA DFT parameters for the third-order Birch-Murnaghan cold curve of anhydrous phase B, as reported in Song et al. (2023). The vertical energy shift $E_0$ does not affect the shape of the cold curve (i.e., derivative with respect to volume) and is thus not included here. Note the conversion \(1\,\mathrm{GPa}\cdot\text{\AA}^3 = 0.006241509\,\mathrm{eV}\) for evaluation of Equation~\ref{eq:bm3_cold_curve}.}
    \label{tab:anhB_coldcurve}
    \begin{tabular}{lcccc}
        \toprule
        DFT method
        & $V_0$ ($\mathrm{\AA^3}$/cell)
        & $V_0$ ($\mathrm{\AA^3}$/atom)
        & $B_0$ (GPa)
        & $B_0'$ \\
        \midrule
        LDA & 826.42 & 9.6095 & 163.75 & 4.25 \\
        GGA & 856.48 & 9.9591 & 146.81 & 4.26 \\
        \bottomrule
    \end{tabular}
\end{table}

We calculate in this example how much uncertainty in the cold curve of anhydrous phase B can be reduced with a small number of hypothetical quantum computations of the ground state energy at distinct volumes/bond lengths. Key to the approach is the 3rd order BM equation. That is:

\begin{equation}
E(V)
=
E_0
+
\frac{9V_0B_0}{16}
\left[
B_0'
\left(
\left(\frac{V_0}{V}\right)^{2/3}-1
\right)^3
+
\left(
\left(\frac{V_0}{V}\right)^{2/3}-1
\right)^2
\left(
6-4\left(\frac{V_0}{V}\right)^{2/3}
\right)
\right]
\label{eq:bm3_cold_curve}
\end{equation}
is the cold curve equation with $E_0$ an initial energy, $V_0$ a reference volume, $V$ is the strained volume, $B_0$ bulk modulus, $B'_0$ derivative of bulk modulus with respect to pressure; we may refer to these four parameters jointly as the vector $\boldsymbol{\theta}$. Assume the pairs $(V_i, E_i)$ correspond to data points of input volume and ground-state energy from a quantum computer. We consider two use cases below.

\subsubsection{Sequential Bayesian discrimination of DFT cold curves}
We first consider whether sequential ground-state energy calculations can
distinguish between the LDA and GGA cold-curve predictions for anhydrous
phase B. Let
\[
M \in \{\mathrm{LDA},\mathrm{GGA}\}
\]
denote the candidate DFT model, and let $E_M(V)$ denote the corresponding
Birch--Murnaghan cold curve. The LDA and GGA curves are considered to be two
hypotheses for the actual energy--volume curve.

For each simulation replication, we assume without essential loss of generality that one of the two curves is indeed
the data-generating model,
\[
M_{\mathrm{true}}
\in
\{\mathrm{LDA},\mathrm{GGA}\}.
\]
As such, simulated quantum-computing energy observations
are generated according to the statistical model
\begin{equation}
y_i
=
C_{\mathrm{true}}
+
E_{M_{\mathrm{true}}}(V_i)
+
\epsilon_i,
\qquad
\epsilon_i
\stackrel{\mathrm{ind.}}{\sim}
\mathcal{N}(0,\sigma^2),
\qquad i=1,\ldots,n,
\label{eq:sequential_data_generation}
\end{equation}
where $E_{M_{\mathrm{true}}}(V_i)$ is the true cold curve energy, $C_{\mathrm{true}}$ is an additive energy shift to align the DFT curves with quantum computed output, and $\sigma$ is a standard deviation parameter that represents the assumed error of the quantum-computed output data. This assumption stipulates that the actual energy curve has a shape given by LDA or GGA but could be vertically shifted by some amount of scalar bias. Because the BM3 model is physically derived, we do not expect substantial volume-dependent discrepancy, though the discussion highlights discrepancy more generally. Additionally, a symmetric, 0-mean distribution is plausible for $\epsilon_i$ because an error due to, e.g., a Trotter approximation or discretization is assumed a priori equally likely to be positive or negative. Moreover, a systematic bias in either the positive or negative direction can be considered with a priori correlated errors, which is further examined at the end of the section.

Volumes $V_i$ are uniformly sampled within a prescribed window specified by the subject matter expert.
After each ground state energy is calculated on the quantum computer, the competing hypotheses are evaluated. That is, for model
$M\in\{\mathrm{LDA},\mathrm{GGA}\}$, the statistical model is
\begin{equation}
y_i
=
C_M
+
E_M(V_i)
+
\epsilon_i,
\qquad
\epsilon_i
\stackrel{\mathrm{ind.}}{\sim}
\mathcal{N}(0,\sigma^2),
\end{equation}
where $C_M$ is a location shift that matches absolute energy between the
quantum-computed data and the DFT cold curve associated with
model $M$. Since a constant vertical shift
does not inform the shape of the cold curves, $C_M$ is integrated out as a statistical random effect parameter. We assign a very diffuse prior to the vertical offset parameter of each model, that is:
\begin{equation}
C_M
\sim
\mathcal{N}(\mu_C,\tau_C^2),
\qquad
M\in\{\mathrm{LDA},\mathrm{GGA}\},
\label{eq:offset_prior}
\end{equation}
where the same hyperparameters $(\mu_C,\tau_C^2)$ are used under both
models (set to 0 and 10,000, respectively). Because the prior variance is so large for $C_M$, inference
depends only on the difference in shapes between the hypotheses, rendering the exact offset value immaterial. Due to the Gaussian distribution on $C_M$, an analytical form is available for the quantum computed data conditional on the model, that is
\begin{equation}
\mathbf{y}_{1:n}\mid M
\sim
\mathcal{N}
\left(
\mathbf{E}_{M,1:n}
+
\mu_C\mathbf{1},
\;
\sigma^2 I_n
+
\tau_C^2\mathbf{1}\mathbf{1}^{T}
\right),
\label{eq:marginal_model}
\end{equation}
where
\[
\mathbf{y}_{1:n}
=
(y_1, ...,y_n)^T
\]
and
\[
\mathbf{E}_{M,1:n}
=
\left(
E_M(V_1), ...,E_M(V_n)
\right)^T.
\]

Before any quantum computed data have been generated, we assume equal probabilities for LDA and GGA \textit{a priori}:
\begin{equation}
P(M=\mathrm{LDA})
=
P(M=\mathrm{GGA})
=
\frac{1}{2}.
\label{eq:model_priors}
\end{equation}
By Bayes' rule and the law of total probability, the LDA posterior probability after generating $n$ quantum-computed ground state energies is
\begin{equation}
P(\mathrm{LDA}\mid\mathbf{y}_{1:n})
=
\frac{
p(\mathbf{y}_{1:n}\mid\mathrm{LDA})
P(\mathrm{LDA})
}{
p(\mathbf{y}_{1:n}\mid\mathrm{LDA})P(\mathrm{LDA})
+
p(\mathbf{y}_{1:n}\mid\mathrm{GGA})P(\mathrm{GGA})
}.
\label{eq:posterior_lda}
\end{equation}
$P(\mathrm{GGA}\mid\mathbf{y}_{1:n})$ is similarly computed. The Bayes factor simplifies to
\begin{equation}
\frac{
P(\mathrm{LDA}\mid\mathbf{y}_{1:n})
}{
P(\mathrm{GGA}\mid\mathbf{y}_{1:n})
}
=
\frac{
p(\mathbf{y}_{1:n}\mid\mathrm{LDA})
}{
p(\mathbf{y}_{1:n}\mid\mathrm{GGA})
}.
\label{eq:bayes_factor}
\end{equation}
As such, each additional ground-state energy calculation provides additional evidence in favor of either LDA or GGA.

Assuming true ground state energies follow one of LDA or GGA, then the sequence of posterior probabilities after each ground state energy will tend with probability 1 to the correct model. In other words, consider the trajectory
\begin{equation}
P(M_{\mathrm{true}}\mid y_1),\;
P(M_{\mathrm{true}}\mid y_1,y_2),\;
... ,\;
P(M_{\mathrm{true}}\mid\mathbf{y}_{1:n}),
\label{eq:posterior_trajectory}
\end{equation}
which gives the sequential accumulation of evidence in favor of the
correct, data-generating cold curve. The posterior probability assigned to the true model is a bounded submartingale and therefore converges almost surely, with convergence to one under standard identifiability conditions in this finite-model scenario \citep{kass1995bayes, chib2016bayes}. For a given quantum-computing error level (i.e., $\sigma$), the sequential analysis is repeated 1000 times. We monitor, for each sample size $n$, whether a high posterior probability is exceeded, i.e., whether
\begin{equation}
P(M_{\mathrm{true}}\mid\mathbf{y}_{1:n}) > 0.999.
\label{eq:correct_model_threshold}
\end{equation}
We also keep track of the smallest value of $n$ such that 95\% and 99\% of the 1000 simulation trajectories exceed the threshold above. We consider these points to indicate the number of quantum-computed data points needed to achieve 95\% and 99\% reliability for identifying the correct cold curve.

\begin{figure}[htbp]
    \centering
    \includegraphics[width=.99\textwidth]{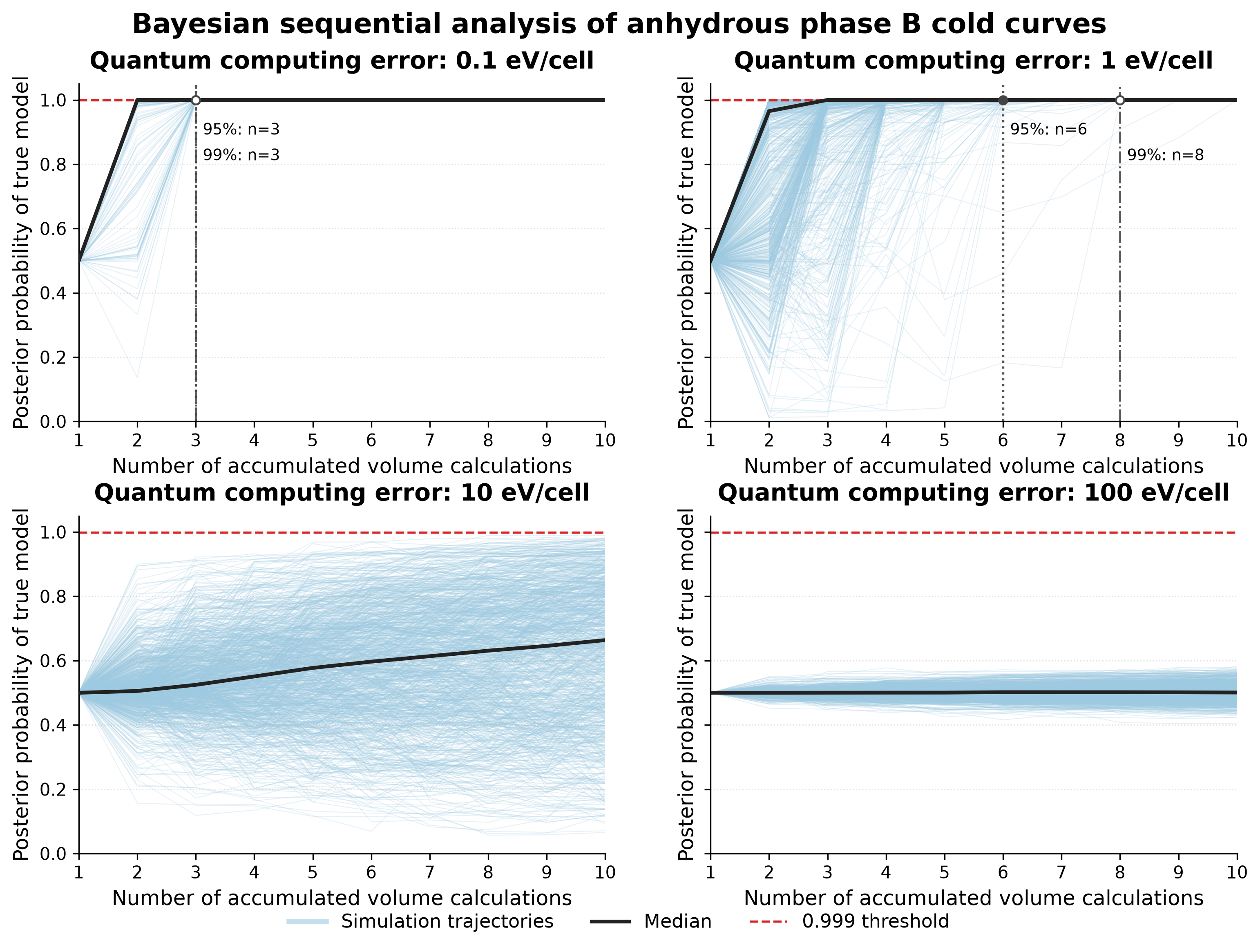}
    \caption{Results of the sequential posterior analysis of simulated quantum calculations over four order-of-magnitude error levels, where each error level is in a different quadrant. Less than 10 calculations are needed for error level 1 eV/cell or less, shown on the top row, for both 95\% and 99\% reliability. Moreover, 1 eV/cell error requires less than 10 times the number of computations for the 0.1 eV/cell error level. This suggests 1 eV/cell as a rough order-of-magnitude error target, since resources roughly scale with the accuracy level. More on this approximate resource-scaling argument is discussed in the text.}
    \label{fig:seq_Bayes}
\end{figure}

We show a simulation example where LDA is considered, without essential loss of generality, to be the true data generating model in Figure~\ref{fig:seq_Bayes}. The volumes are sampled uniformly and independently in the range
\begin{equation}
V_i
\stackrel{\mathrm{ind.}}{\sim}
\mathrm{Uniform}\!\left(
0.7\,V_{0,\mathrm{LDA}},
\,1.1\,V_{0,\mathrm{LDA}}
\right),
\qquad i=1,\ldots,n,
\label{eq:lda_volume_sampling}
\end{equation}
where
\[
V_{0,\mathrm{LDA}}
=
\frac{826.42}{86}
\approx
9.6095\ \mathrm{\AA^3/atom}.
\]
In units of $\mathrm{\AA^3/atom}$, the sampling interval is
$V_i
\in
[6.7267,\;10.5705]$.

These results in Figure~\ref{fig:seq_Bayes} are informative for pinpointing tradeoffs between ground state energy accuracy and approximate QC resources required. A preliminary estimate suggests that if accuracy is increased by a factor of 10, then the number of resources (i.e., T-gates) should also \textit{roughly} increase by a factor of 10 \citep{babbush2018encoding}. However, going from 0.1 eV/cell error to 1 eV/cell error increases the number of accumulated volume calculations from 3 to 6 (for 95\% discrimination reliability), suggesting that, in terms of total resource tradeoffs, six end-to-end calculations at 1 eV/cell error would be more efficient than 3 0.1 eV/cell errors. On the other hand, going from 1 eV/cell to 10 eV/cell requires many more than $10\times 6 = 60$ computations to reach the 95\% discrimination reliability level (at least 200 computations, extending beyond the 10 computations displayed in Figure~\ref{fig:seq_Bayes}).

The preceding arguments rely on a proxy for the total quantum resources required to achieve a specified inference objective -- the product of the number of calculations and the resources required per calculation. That is \begin{equation}
R_{\mathrm{total}}(\sigma)
\propto
\frac{n_{95}(\sigma)}{\sigma},
\label{eq:resource_proxy}
\end{equation}
where \(n_{95}(\sigma)\) is the number of quantum calculations required to achieve 95\% discrimination reliability at error standard deviation \(\sigma\), assuming the resources per calculation scale as \(1/\sigma\). We note this approximate scaling with $1/\sigma$ is based upon the Heisenberg limit and in practice the scaling could actually exceed linear, which would only add further support for the claim that the most precise individual quantum calculation is not necessarily the most resource efficient for a scientific inference problem. Under the approximate inverse-precision scaling discussed above, the results suggest that an error of order 1 eV/cell may be more resource efficient than 0.1 eV/cell. This conclusion should not be interpreted as a universal optimal precision for quantum calculations but rather applicable to this specific problem. Nonetheless, similar simulation studies may be performed to plan for quantum computing for applications of interest beyond discriminating between LDA and GGA for anhydrous phase B.

\subsubsection{Direct inference of the cold curve and its parameters}
The previous illustration of Bayesian sequential analysis can be generalized to a setting where there are a finite set of candidate cold curves. Even if there is model misspecification (i.e., the true cold curve is not one of the candidate models), under standard regularity, identifiability, and uniqueness conditions, asymptotically the posterior probability of the Kullback-Leibler closest candidate model will converge to one almost surely \citep{kleijn2006misspecification, berk1966limiting}. However, if the quantum computed data are of a sufficiently high accuracy, then one can consider such data as approximately ground truth values which can be used to directly fit the parameters of the BM cold curve, as opposed to discriminating between a finite number of candidate cold curves.

We therefore next consider direct Bayesian inference of the cold curve for
anhydrous phase B, $\mathrm{Mg}_{14}\mathrm{Si}_5\mathrm{O}_{24}$, using
quantum computed data, and again assuming the cold curve is represented using a BM3 energy model where
\[
\boldsymbol{\theta}
=
(E_0,V_0,B_0,B_0')
\]
denotes the vector of cold-curve parameters. As before, $E_0$ is the
equilibrium reference energy, $V_0$ is the equilibrium volume, $B_0$
is the bulk modulus, and $B_0'$ is the pressure derivative of the bulk
modulus. In contrast to the previous example, we are not restricted to only two hypothetical BM3 curves and are instead inferring parameters of BM3 directly.

We assume for the purpose of generating simulated data, also as before, that the LDA cold curve is the true
energy--volume relationship. The LDA parameters used to generate the
synthetic quantum-computing observations are given in
Table~\ref{tab:anhB_coldcurve}, and we use $E_0 = 0$ without loss of generality for the purposes of simulating ground state energies (the exact DFT shift value is arbitrary). The published equilibrium volume of
$826.42~\mathrm{\AA^3}$ corresponds to an 86-atom computational cell,
or approximately $9.6095~\mathrm{\AA^3/atom}$. Conditional on the
BM3 parameters, the quantum computed ground state energies are modeled statistically as
\begin{equation}
E_i \mid \boldsymbol{\theta},\sigma
\stackrel{\mathrm{ind.}}{\sim}
\mathcal{N}
\left(
E(V_i;\boldsymbol{\theta}),
\sigma^2
\right),
\qquad i=1,\ldots,n,
\label{eq:anhB_normal_model}
\end{equation}
where $\sigma$ represents the error of the
quantum-computing energy calculation. Because the BM3 model is
expressed in eV/atom, an assumed error of $\sigma_{\mathrm{cell}}$
eV for the 86-atom cell is converted according to
\begin{equation}
\sigma
=
\frac{\sigma_{\mathrm{cell}}}{86}.
\label{eq:cell_atom_error_conversion}
\end{equation}

Independent uniform prior distributions are assigned to the four
cold-curve parameters,
\begin{equation}
\theta_j
\stackrel{\mathrm{ind.}}{\sim}
\mathrm{Uniform}(a_j,b_j),
\qquad j=1,...,4,
\end{equation}
with the prior bounds given in Table~\ref{tab:anhB_prior_bounds}.
The bounds are made wide so that the posterior uncertainty is primarily determined by the simulated
ground-state energy calculations rather than prior constraints.

\begin{table}[htbp]
    \centering
    \caption{Uniform prior bounds used for BM3 parameter inference for anhydrous phase B. }
    \label{tab:anhB_prior_bounds}
    \begin{tabular}{lccc}
        \toprule
        Parameter & Lower bound & Upper bound & Units \\
        \midrule
        $E_0$   & $-10$ & $10$  & eV/atom \\
        $V_0$   & $8.5$ & $10.8$ & $\mathrm{\AA^3/atom}$ \\
        $B_0$   & $80$  & $250$ & GPa \\
        $B_0'$  & $0.5$ & $12$  & dimensionless \\
        \bottomrule
    \end{tabular}
\end{table}

For the simulation study, 10 total ground-state data points are considered. Five volumes are
chosen close to the equilibrium volume,
\begin{equation}
\frac{V_i}{V_0}
\in
\{0.94,\,0.97,\,1.00,\,1.03,\,1.06\},
\end{equation}
while an additional five volumes extend further away from equilibrium and into compression
\begin{equation}
\frac{V_i}{V_0}
\in
\{0.90,\,0.85,\,0.80,\,0.75,\,0.70\}.
\end{equation}
We choose a split in this way because near-equilibrium calculations primarily inform $E_0$, $V_0$,
and $B_0$, but calculations farther from equilibrium provide
much more information about $B_0'$. Note that in practice, the cold curve is typically used for a restricted range of pressures and volumes; the wide volume range here is used only to help better infer $B'_0$. An additional practical consideration is that one would not know the exact value of $V_0$ before selecting evaluation volumes, but using an initial guess (such as from a DFT calculation) would be appropriate.

Under the Gaussian data model, the posterior distribution is
\begin{align}
p(\boldsymbol{\theta}
\mid
\mathbf{E},\mathbf{V},\sigma^2)
&\propto
p(\mathbf{E}
\mid
\mathbf{V},\boldsymbol{\theta},\sigma^2)
p(\boldsymbol{\theta})
\nonumber\\
&\propto
\left[
\prod_{i=1}^{n}
\exp
\left\{
-\frac{
\left[
E_i-E(V_i;\boldsymbol{\theta})
\right]^2
}{
2\sigma^2
}
\right\}
\right],
\label{eq:anhB_posterior}
\end{align}
where $p(\boldsymbol{\theta})$ imposes the uniform prior bounds in
Table~\ref{tab:anhB_prior_bounds}. The normalization constant of the
Gaussian likelihood has been omitted in
Eq.~\eqref{eq:anhB_posterior} because it does not depend on
$\boldsymbol{\theta}$.

Because the BM3 energy is nonlinear in its parameters, the resulting
posterior distribution is not available in closed form. We therefore
sample from the posterior using a slice-within-Gibbs Markov chain Monte
Carlo algorithm \citep{neal2003slice}. Each scalar component of
$\boldsymbol{\theta}$ is updated sequentially using a univariate slice
sampling step conditional on the current values of the remaining
parameters. The chains are run for $50{,}000$ iterations and the first
$10{,}000$ iterations are discarded as burn-in; diagnostics supported convergence, with $\hat{R} < 1.02$ for all parameters and error levels. $\hat{R}$ was computed identically to \citet{plummer2006coda}.

Posterior uncertainty in the cold curve is obtained by propagating
the retained parameter samples through Eq.~\eqref{eq:bm3_cold_curve}.
For posterior draw $\boldsymbol{\theta}^{(m)}$, the corresponding cold
curve is
\begin{equation}
E^{(m)}(V)
=
E(V;\boldsymbol{\theta}^{(m)}).
\end{equation}
Pointwise posterior medians and credible intervals are then computed
from the collection
$\{E^{(m)}(V)\}_{m=1}^{M}$ over a dense grid of volumes, where $M$ is the total number of retained posterior samples. This
representation provides uncertainty quantification directly on the
energy--volume curve in addition to uncertainty in the individual BM3
parameters. The procedure is repeated for several assumed
quantum-computing error levels to determine how improvements in
ground-state energy accuracy translate into reduced uncertainty in
the inferred cold curve. Results are shown below in Figures \ref{fig:post_cold_curve_UQ} and \ref{fig:post_pairs}, and uncertainty reduction quantification is shown in Table~\ref{tab:cold_curve_uq_reduction} for the cold curve and specifically for BM3 parameters in Table~\ref{tab:bm_mcmc_posterior}. Finally, to show variation in inferences due to variability in simulated QC data, see Table~\ref{tab:bm3_replication_1ev} in the case of 1 eV/cell error.

\begin{figure}[htbp]
    \centering
    \includegraphics[width=.99\textwidth]{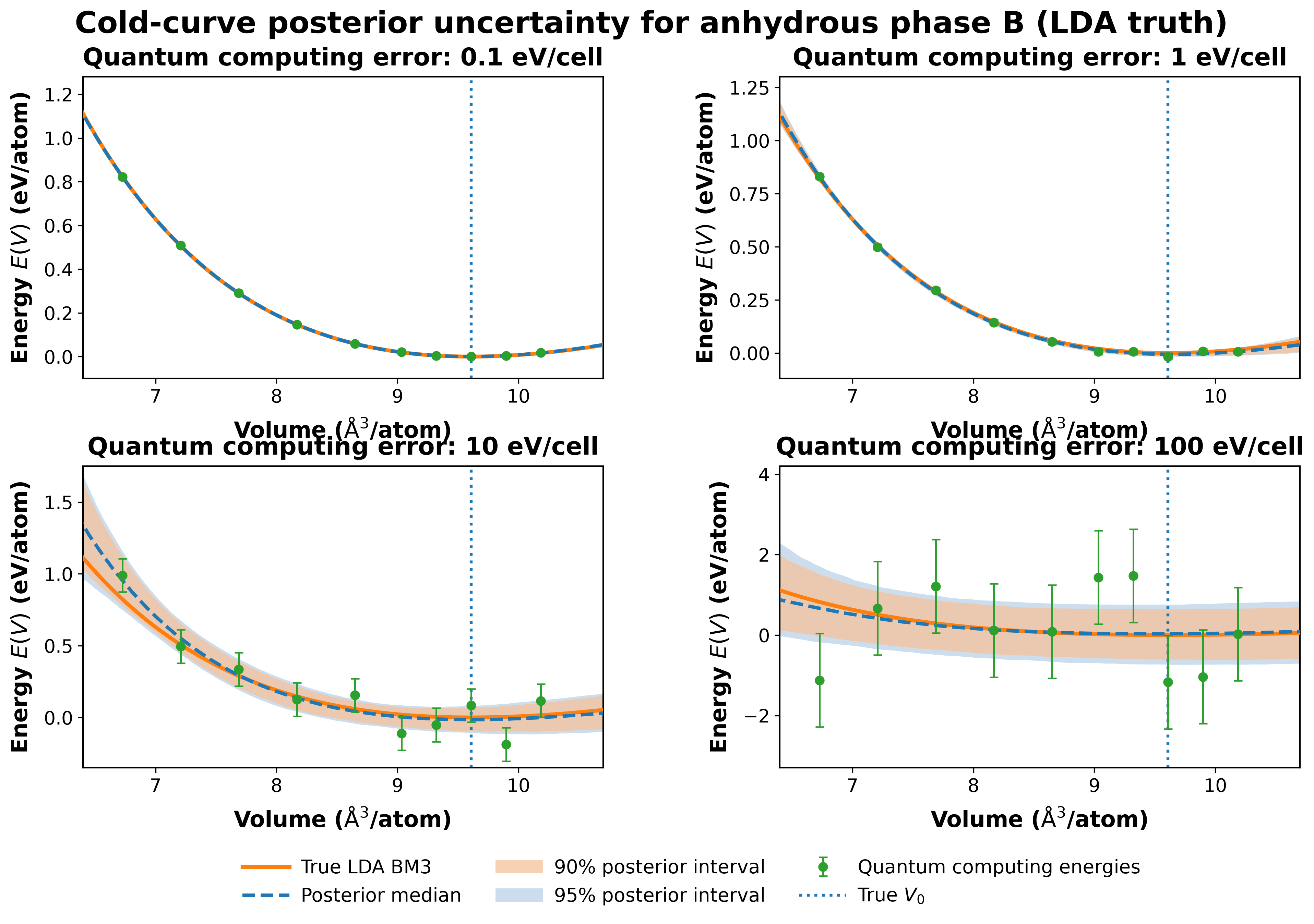}
    \caption{Illustration of narrowing of posterior credibility intervals for the anhydrous phase B cold curve given quantum computations; median inference is close to simulation truth even for the largest error level, 100 eV/cell.}
    \label{fig:post_cold_curve_UQ}
\end{figure}

\begin{figure}[htbp]
    \centering
    \includegraphics[width=.99\textwidth]{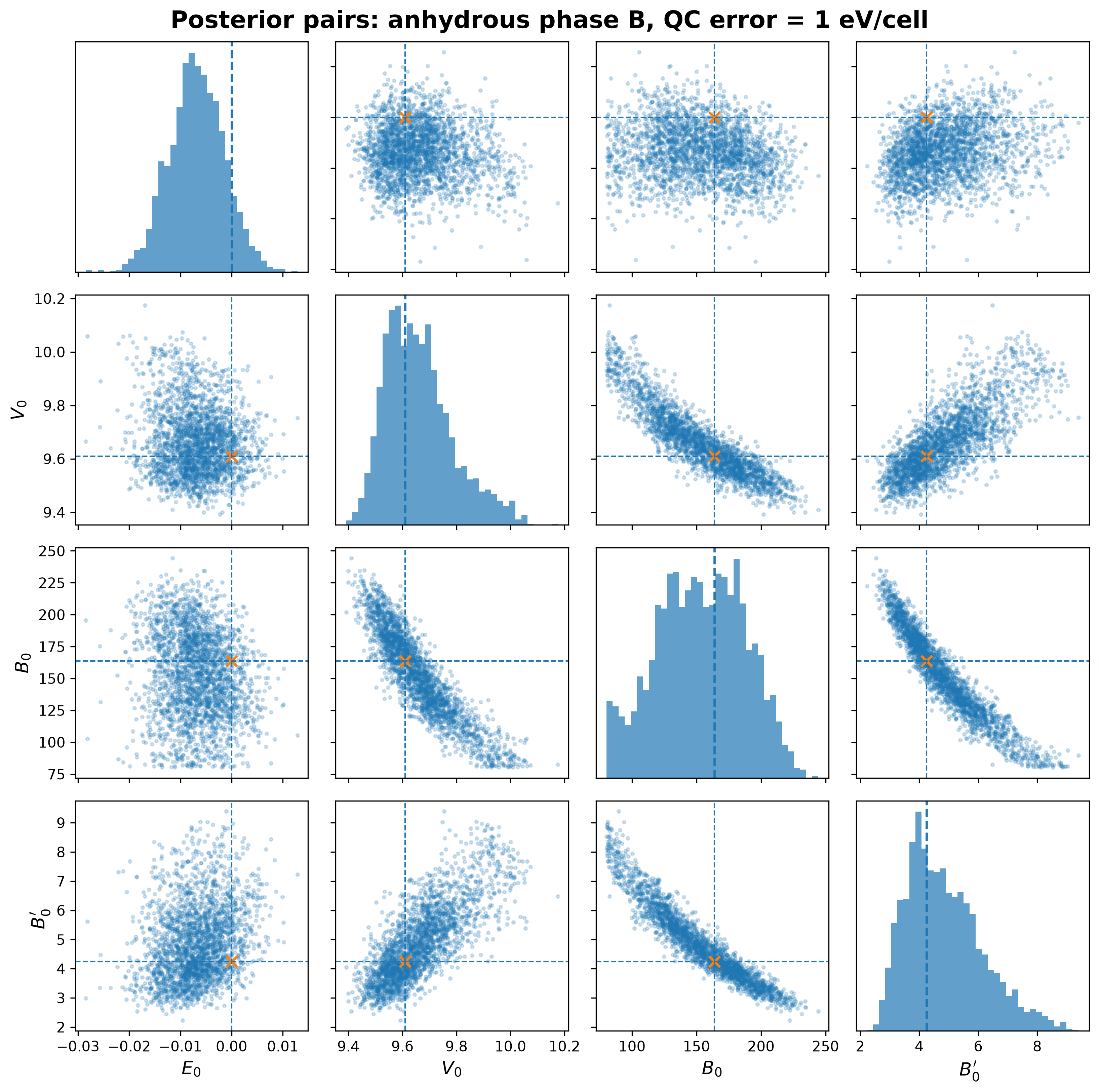}
    \caption{Posterior pairs plots for BM parameters with true simulation parameters marked with \textbf{x}, which generally lie well within each of the marginal distributions. Substantial correlations are shown between $B_0$ and $V_0$, $B_0$ and $B'_0$, and $B'_0$ and $V_0$; despite correlations between individual parameters, the individual parameters are well constrained in the sense that their marginal posteriors concentrate around the true simulation parameters as compared to priors.}
    \label{fig:post_pairs}
\end{figure}

\begin{table}[htbp]
\centering
\caption{Posterior reduction in uncertainty of the anhydrous phase B cold curve for varying order-of-magnitude quantum computing errors used in simulation. We indicate uncertainty with the mean width of a 95\% posterior credible interval over a volume range that encapsulates measurements, $0.66V_0$--$1.12V_0$.}
\label{tab:cold_curve_uq_reduction}
\begin{tabular}{ccccc}
\toprule
QC error & Mean 95\% width & Mean 95\% width &
95\% width at $V_0$ & Reduction vs. 100 eV/cell \\
(eV/cell) & (eV/atom) & (eV/cell) &
(eV/atom) & (\%) \\
\midrule
100 & 1.6212 & 139.42 & 1.5767 & -- \\
10 & 0.25185 & 21.659 & 0.19415 & 84.5 \\
1 & 0.035200 & 3.0272 & 0.020089 & 97.8 \\
0.1 & 0.003566 & 0.3067 & 0.002062 & 99.78 \\
\bottomrule
\end{tabular}
\end{table}

\begin{table}[htbp]
\centering
\caption{Posterior mean, standard deviation, and standard deviation reduction are displayed for anhydrous phase B posterior parameters, including all four orders of magnitude assumed for quantum computing error. LDA is used for simulation truth. Reduction in standard deviation is reported relative to the largest error of 100 eV/cell. An important finding is that bulk modulus does not concentrate until quantum-computing error reaches 1 eV/cell.}
\label{tab:bm_mcmc_posterior}
\begin{tabular}{clrrrr}
\toprule
QC error & Parameter & True value &
Posterior mean & Posterior SD &
SD reduction \\
(eV/cell) & & & & & vs. 100 eV (\%) \\
\midrule
100 & $E_0$ (eV/atom) & 0 & -0.0005 & 0.3828 & 0.0 \\
    & $V_0$ ($\mathrm{\AA}^3$/atom) & 9.6095 & 9.4251 & 0.6259 & 0.0 \\
    & $B_0$ (GPa) & 163.75 & 152.61 & 48.12 & 0.0 \\
    & $B_0'$ & 4.25 & 5.0266 & 3.2127 & 0.0 \\
\midrule
10 & $E_0$ (eV/atom) & 0 & -0.0222 & 0.0502 & 86.9 \\
   & $V_0$ ($\mathrm{\AA}^3$/atom) & 9.6095 & 9.6327 & 0.3894 & 37.8 \\
   & $B_0$ (GPa) & 163.75 & 160.55 & 47.55 & 1.2 \\
   & $B_0'$ & 4.25 & 6.7361 & 2.7215 & 15.3 \\
\midrule
1 & $E_0$ (eV/atom) & 0 & -0.00690 & 0.00541 & 98.6 \\
  & $V_0$ ($\mathrm{\AA}^3$/atom) & 9.6095 & 9.6634 & 0.1259 & 79.9 \\
  & $B_0$ (GPa) & 163.75 & 152.94 & 33.53 & 30.3 \\
  & $B_0'$ & 4.25 & 4.8714 & 1.2706 & 60.5 \\
\midrule
0.1 & $E_0$ (eV/atom) & 0 & 0.000043 & 0.000535 & 99.9 \\
    & $V_0$ ($\mathrm{\AA}^3$/atom) & 9.6095 & 9.6018 & 0.00983 & 98.4 \\
    & $B_0$ (GPa) & 163.75 & 167.12 & 3.214 & 93.3 \\
    & $B_0'$ & 4.25 & 4.1343 & 0.1003 & 96.9 \\
\bottomrule
\end{tabular}
\end{table}

\begin{table}[htbp]
\centering
\caption{To examine variability across repeated sampling of quantum-computed data, we show posterior estimates over twenty independently generated synthetic data sets where LDA is assumed simulation truth and 1 eV/cell error. Each column shows a mean with standard deviation, indicating variability over repeated sampling, in parentheses.}
\label{tab:bm3_replication_1ev}
\begin{tabular}{lccc}
\toprule
Parameter & True value & Posterior mean & Posterior SD \\
\midrule
$E_0$ (eV/atom) & 0.0000 &
$-0.00158\;(0.00537)$ &
$0.00539\;(0.00016)$ \\
$V_0$ ($\mathrm{\AA}^3$/atom) & 9.6095 &
$9.6540\;(0.1091)$ &
$0.1093\;(0.0212)$ \\
$B_0$ (GPa) & 163.75 &
$158.18\;(26.73)$ &
$29.81\;(3.02)$ \\
$B_0'$ & 4.25 &
$4.635\;(0.822)$ &
$1.099\;(0.167)$ \\
\bottomrule
\end{tabular}
\end{table}

We have assumed independent errors for distinct volumes in the previous cold-curve analyses, an assumption that appears reasonable for quantum computations that are conducted independently of each other. Despite this independence assumption, our analyses are still robust to correlated errors or systematic bias. To see this, consider when errors are dominated by a bias function $\delta(V)$, whose prior is a 0-mean Gaussian process with covariance matrix at computed volumes $K$. Marginalizing over $\delta(.)$ gives the likelihood $\mathbf E\mid\boldsymbol{\theta}\sim N(\boldsymbol{\mu}(\boldsymbol{\theta}),K+\sigma^2I)$, where $\boldsymbol{\mu}(\boldsymbol{\theta})$ denotes the BM3 energies at the evaluated volumes, and the marginal scale of $\delta(.)$ is $\tau >> \sigma$. For a squared-exponential covariance kernel, as the correlation length becomes large relative to the volume range, $K$ approaches $\tau^2\mathbf 1\mathbf 1^\top$, corresponding to a common vertical energy shift. This is absorbed by the vertical shift parameter $E_0$ but does not affect the remaining parameters and therefore does not change the inferred cold-curve shape. For shorter-range correlations, we estimate via a Laplace approximation that a correlation length-scale of 5\% of the total volume range ($.018V_0$) increases cold-curve uncertainty by about 6--8\% under the conditions examined. The important idea is that it is the magnitude of errors that exerts most control over uncertainty reduction, even if error is primarily due to a systematic bias instead of random variation.

\subsection{$^{239}$Pu(n,2n) cross section}
In principle, the calculation of a ground state energy corresponding to a particular Hamiltonian is straightforward, for example involving a combination of Trotterization or qubitization and QPE. Another potential quantum computing application is to derive the cross section for a nuclear reaction such as (n,2n) for Plutonium-239 (that is, a neutron is impinged on a $^{239}$Pu target and two neutrons are emitted) by simulation of the appropriate Hamiltonian dynamics on a quantum computer (see e.g. \cite{kwgf-jdbn} and \cite{Briceno:2026hbx} for examples of this workflow for reaction dynamics). While this may be a longer-term goal of quantum computing as it requires large simulation times, we show here via a similar analysis that even a single well-chosen quantum computation of cross section can significantly reduce uncertainty as quantified by reduction in cross-section standard deviation exceeding 50\%. Principles from statistical experimental design have been used recently to optimally choose experiments that reduce uncertainties in nuclear data cross sections, as in \citet{neudecker2025machine} and \citet{thompson2026selection} -- the following analysis proceeds in a similar way, assuming the data have been generated by a quantum computer.

We use the same statistical modeling strategy as the cold curve example, with a few important distinctions: i) The physics model is not an analytical form as Birch-Murnaghan, but rather the output of a physics code, such as the Hauser-Feshbach statistical model implemented in $\texttt{CoH}_3$ \citep{Kawano2021}, ii) The prior distribution is determined such that the spread in cross sections is broadly consistent with previous experiments on (n,2n) cross section measurements; see Figure~\ref{fig:prior_cross_section} below, and iii) An efficient computation scheme via importance sampling (specifically, sampling importance resampling; see \citet{rubin1987sir, smith1992bayesian}) is conducted to sample from the posterior distribution; this is advantageous because it does not require any additional evaluations of the numerical code, which is costly, once the prior cross-section curves have been sampled.

The Hauser-Feshbach statistical theory \citep{HauserFeshbach} is used to calculate scattering observables for compound nuclear reactions, that is reactions in which the incident particle essentially thermalizes with the target nucleus losing memory of the incident channel. Observables, such as cross sections and angular distributions, from compound reactions of medium- and heavy-mass targets are widely used for compiling nuclear data libraries, such as ENDF \citep{Nobre2026}, JEFF \citep{JEFF40n}, and JENDL \citep{JENDL5}. The Hauser-Feshbach statistical theory models the formation of the compound nucleus and then uses the calculated transmission coefficient for all outgoing channels of interest to predict the cross sections. Tens of parameters are used as inputs for the underlying physics models within the Hauser-Feshbach framework, including those in the optical model, level densities, $\gamma$-ray strength functions, pre-equilibrium model, and fission barriers. All of these parameters are varied in this work to construct the prior cross section samples.

We describe the importance-sampling based posterior computation for cross sections here. Denote a cross section curve output by the physics code as $C(E; \boldsymbol{\theta})$ for incident energy $E$ and parameters $\boldsymbol{\theta}$, and assume each prior curve from $j = 1,..., m = 1000$ is drawn with respect to a corresponding parameter $\boldsymbol{\theta}_j$. To sample from the posterior, we resample with replacement from the set of prior curves $C(E, \boldsymbol{\theta}_j)$ with weight proportional to the likelihood $p(y|\boldsymbol{\theta}_j)$. In determining $p(y|\boldsymbol{\theta}_j)$, we use either a normal or $t_3$ (heavy-tailed) data distribution as before; that is:

\[
\begin{aligned}
\textbf{Normal data model:}\qquad
y_i \mid \boldsymbol{\theta},\sigma
&\stackrel{\mathrm{ind.}}\sim
\mathcal{N}\!\left(C(E_i;\boldsymbol{\theta}),\,\sigma^2\right)
\end{aligned}
\]
and
\[
\begin{aligned}
\textbf{Student-}t\textbf{ model:}\qquad
y_i \mid \boldsymbol{\theta},s
& \stackrel{\mathrm{ind.}}\sim
t_{3}\!\left(C(E_i;\boldsymbol{\theta}),\,s = \frac{\sigma}{\sqrt{3}}\right),
\end{aligned}
\]
where in contrast to the previous example the prior over $\boldsymbol{\theta}$ is implicit based on the draws that cover experimental data, as is shown in Figure~\ref{fig:prior_cross_section}. Note that $y_i$ is the cross-section data in millibarns (mb) for a particular cross-section incident energy $E_i$, and the scale $s$ of the $t_3$ distribution is such that the variance is equivalent to the normal data model (specifically, for normal standard deviation $\sigma$, the scale $s = \frac{\sigma}{\sqrt{3}}$ equates variances with 3 degrees of freedom; the variance is not defined for 2 or less degrees of freedom).

In general, if the target distribution lacks sufficient overlap with the trial distribution (i.e., the prior in this case), then importance sampling is not a good choice for Bayesian computation. This does not seem to be a major problem here; in particular, the effective sample size as defined by $N_{\mathrm{eff}} = \frac{1}{\sum_{j=1}^{m} w_j^2}$ ranged from 52 to 271 in average over 1,000 repeated simulated datasets, where $w_j$ refer to normalized importance weights, proportional to the likelihood in this instance.

\begin{figure}[htbp]
    \centering
    \includegraphics[width=.99\textwidth]{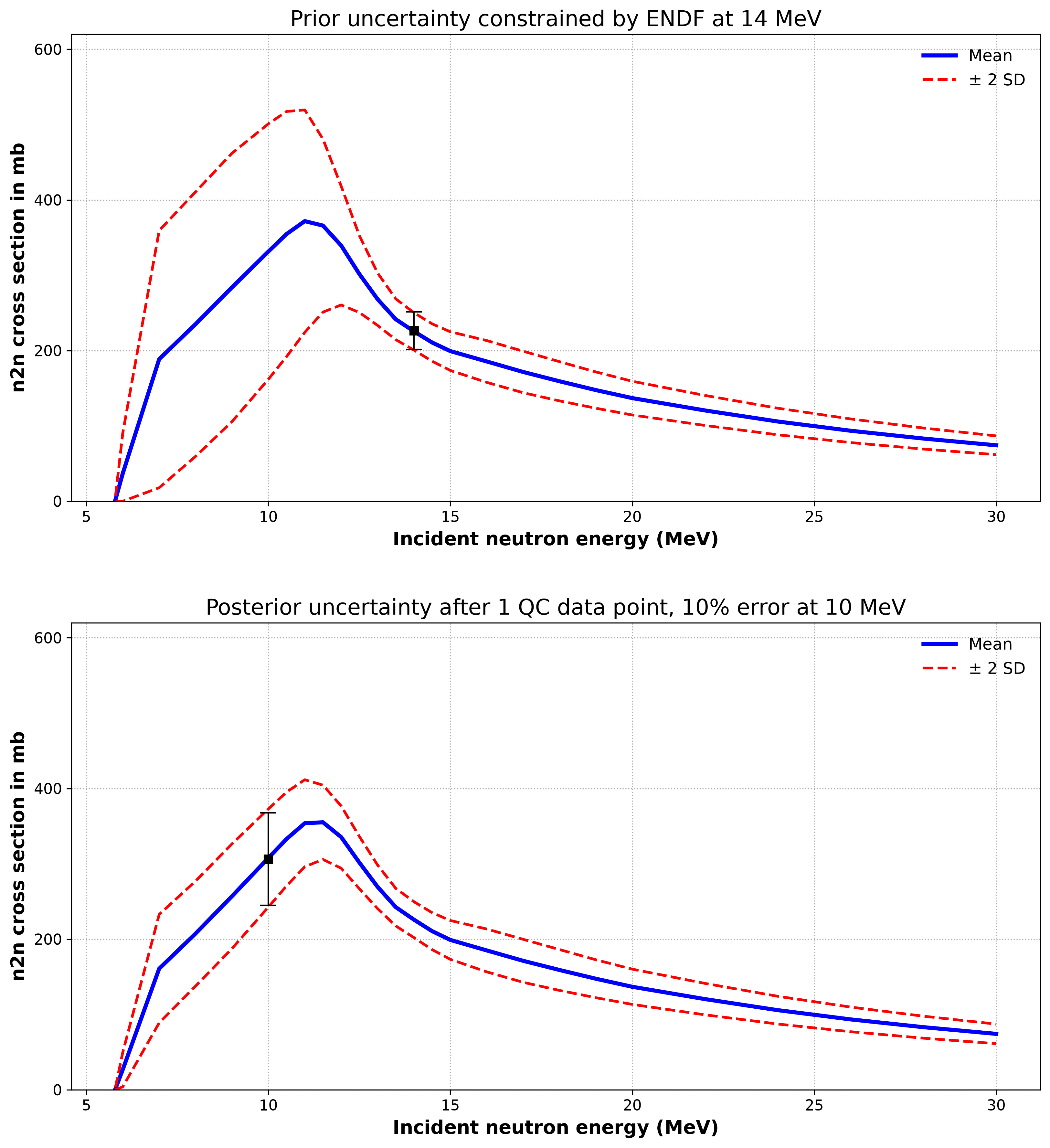}
    \caption{Uncertainty reduction for $^{239}$Pu(n,2n) cross section after a simulated single quantum computed data point of the cross section at 10\% error.}
    \label{fig:UQ_cross_section}
\end{figure}

We did not find a substantial difference between using a $t_3$ distribution or Gaussian distribution, though in either case the posterior distribution for the cross section, as is shown in Figure~\ref{fig:UQ_cross_section}, is constrained. The top panel of this figure shows the reduction of uncertainty in the cross section for a single evaluated value, taken from the ENDF/B-VIII.1 evaluation \citep{Nobre2026}, which serves as an anchor point at 14 MeV incident neutron energy where the nuclear data are trusted. Further, a single simulated quantum computed measurement of the cross section at 10 MeV and 10\% error (i.e., standard deviation of the measurement assumed to be 10\% of the mean value) significantly collapses uncertainty in the threshold region where the cross section rises from zero above 5 MeV incident neutron energy. This is made quantitatively more precise in Table~\ref{tab:sd_reduce}, which shows how much the average standard deviation of the cross section in the 5.8--13.5 MeV incident energy range is reduced from the prior constrained by the ENDF/B-VIII.1 evaluation (i.e., top panel of Figure~\ref{fig:UQ_cross_section}) to the posterior generated from a single quantum computed data point of the cross section at 10\% error (i.e., bottom panel of Figure~\ref{fig:UQ_cross_section}).

\begin{figure}[htbp]
    \centering
    \includegraphics[width=.85\textwidth]{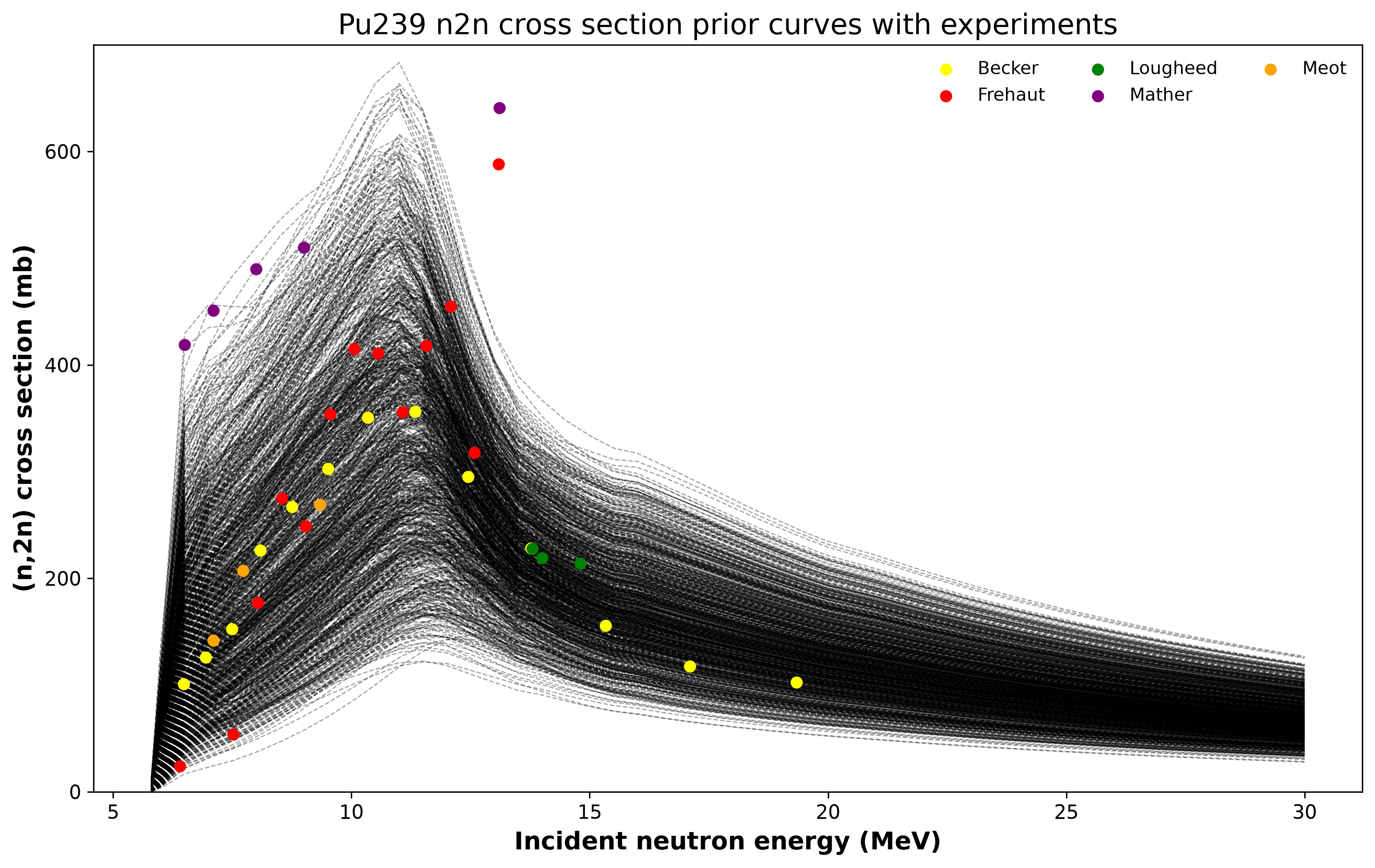}
    \caption{Prior theoretical $^{239}$Pu(n,2n) cross section curves compared to different experiments; each set of experiments is colored distinctly and comes from the references \citet{Meot2021, Lougheed2002, Bernstein2002, Frehaut1986, Mather1972}.}
    \label{fig:prior_cross_section}
\end{figure}

\begin{table}[htbp]
\centering

\captionsetup{skip=8pt}

\caption{Reduction in average standard deviation of the
$^{239}$Pu(n,2n) cross section over the incident neutron energy range
5.8--13.5 MeV. Results are similar for Gaussian and Student-$t$
error models, though the standard deviation over replicated simulated data, shown in parentheses, is expectedly larger for the $t_3$ model. The results displayed are over 1,000 repeated samplings of the 14 MeV anchor data point and the 10 MeV QC data point at 10\% error.}
\label{tab:sd_reduce}

\resizebox{\linewidth}{!}{%
\begin{tabular}{lcc}
\toprule
Scenario
& $t_3$ uncertainty (mb)
& Gaussian uncertainty (mb) \\
\midrule
Average prior SD & 52.1 (2.33) & 53.5 (1.36)\\
Average posterior SD & 19.8 (1.99) & 22.4 (1.28) \\
\bottomrule
\end{tabular}%
}

\end{table}

\section{Discussion and conclusion}
While the statistical approaches we have shown here have potential for uncertainty reduction using quantum computed data, more advanced techniques may also be fruitful. In particular, the field of computer design of experiments \citep{sacks1989design, Santner2018} can be used to extend our approaches, where the design of evaluation points for a quantum computer (e.g., volumes or incident energy, as in the previous examples) can be guided by formal statistical principles. For instance, a sequential design would select points one at a time in order to maximize reduction in posterior variance, as opposed to sampling uniformly in a given input space. A non-uniform sampling strategy becomes important in more complex scenarios with more independent variables.

An additional approach from the computer design and Bayesian model calibration literature has to do with modeling computer simulation inaccuracy with a bias function $\delta(\boldsymbol{x})$, as in the Kennedy-O'Hagan model \citep{kennedy2001bayesian}:
\[
y^{QC}(\mathbf{x})
=
\eta(\mathbf{x},\boldsymbol{\theta})
+
\delta(\mathbf{x})
+
\epsilon,
\]
where the physics model for calibration parameters $\boldsymbol{\theta}$ and input conditions $\mathbf{x}$ is given by $\eta(.,.)$, and $y^{QC}(\mathbf{x})$ is the quantum computing data output for input settings $\mathbf{x}$ (e.g., volume, incident energy). Our current approach uses only $\epsilon$ to account for error in the computer model output, but this is not the ideal way to account for systematic error, which may be more prevalent in different applications besides those investigated here. The developed literature on discrepancy models can be used if validation quantum computing runs show a systematic shift between quantum computed data and externally-known ground truth, in order to account for and mitigate such discrepancy. This is important to avoid artificially confident inferences as precisions increase when the physical model family is improperly specified \citep{Brynjarsdottir2014}.

Our work has shown via two important scientific applications that a small number of hypothetical high accuracy quantum calculations yield sharper inferences of physical quantities. In particular, these demonstrations show that the inference task is an important consideration when determining the appropriate precision of a quantum calculation, and that a more precise calculation is not necessarily the most efficient in terms of quantum resources. Generally speaking, assessing uncertainty reduction with statistical approaches such as Bayesian inference provides a usable framework for ascertaining the scientific value of expensive quantum calculations before they are performed.

\section{Acknowledgments}
This work was carried out under the auspices of the National Nuclear Security Administration of the U.S. Department of Energy at Los Alamos National Laboratory under Contract No. 89233218CNA000001.
The initial cross section samples used for the nuclear data uncertainty reduction were produced through the PARADIGM LDRD DR project (20240031DR) supported by the U.S. Department of Energy LDRD program at Los Alamos National Laboratory. We also acknowledge helpful discussions with Carleton Coffrin and Abhijith Jayakumar regarding cost and resource estimation. AL, GG, and IS gratefully acknowledge support by the Advanced
Simulation and Computing (ASC) program at Los Alamos National Laboratory. Large language models (LLMs) were used for translating plotting and statistical analysis code into Python and to edit the code. LLMs were also used to assist literature search and editing of the manuscript. Authors have checked said content and take full responsibility for the manuscript.

\bibliographystyle{apalike}
\bibliography{references}

\end{document}